\let\WileyBibliographyStyle\bibliographystyle
\renewcommand{\bibliographystyle}[1]{\WileyBibliographyStyle{wiley-citation-order}}
\PassOptionsToPackage{sort&compress}{NJDnatbib}
\documentclass[ASNA,twocolumn]{USG}
\let\bibliographystyle\WileyBibliographyStyle
\usepackage{anyfontsize,placeins,etoolbox,doi,capt-of,pgfplots}
\pgfplotsset{compat=1.18}
\graphicspath{{./}{images/}}
\newcommand{\ket}[1]{\lvert #1\rangle}
\newcommand{\bra}[1]{\langle #1\rvert}

\makeatletter
\newcommand{\templatepatchfailure}{\PackageError{arXiv layout}{Unexpected USG class version}{}}
\let\oddhead@titlepage@info\@empty
\let\evenhead@titlepage@info\@empty
\patchcmd{\@maketitle}{\includegraphics[width=26.5mm]{Wiley_logo.eps}}%
  {\relax}{}{\templatepatchfailure}
\patchcmd{\@maketitle}{\includegraphics[width=56mm]{allergy.eps}}%
  {\relax}{}{\templatepatchfailure}
\patchcmd{\@@articletype}{\includegraphics[width=0.70in]{images/openaccess}}%
  {\relax}{}{\templatepatchfailure}
\patchcmd{\printabstractpart}{\jmkaddress}{{\let\authorsep\relax\jmkaddress}}{}{\templatepatchfailure}
\patchcmd{\@maketitle}{\smash{\@journalfont\@journal}}{\relax}{}{\templatepatchfailure}
\patchcmd{\@maketitle}{\vskip24.36mm}{\vskip9mm}{}{\templatepatchfailure}
\patchcmd{\@maketitle}{\@@articletype}{\relax}{}{\templatepatchfailure}
\patchcmd{\@maketitle}{\vskip8.6mm}{\vskip0mm}{}{\templatepatchfailure}
\def\oddfoot@titlepage@info{\hbox to\textwidth{\hfil\pagenumfont\thepage\hfil}}
\let\evenfoot@titlepage@info\oddfoot@titlepage@info
\def\oddhead@headings@info{\hbox to\textwidth{\hfil\pagenumfont\thepage\hfil}}
\let\evenhead@headings@info\oddhead@headings@info
\historydates{}
\makeatother
\hypersetup{colorlinks=true,citecolor=blue,urlcolor=blue,linkcolor=black,pdftitle={Grover's Algorithm at Thirty: From Oracle Queries to Verified Answers},pdfauthor={Mingzi Jin, Sicheng Hu, Yaqi Bu, Zhihao Zheng and Rong-Hang Chen}}
\begin{document}
\title{Grover's Algorithm at Thirty: From Oracle Queries to Verified Answers}
\author{Mingzi Jin}[https://orcid.org/0009-0004-7970-1068]
\author{Sicheng Hu}
\author{Yaqi Bu}
\author{Zhihao Zheng}
\author{Rong-Hang Chen}
\authormark{Jin \textit{et al.}}
\titlemark{Grover's Algorithm at Thirty}
\address{School of Physics and Astronomy, Beijing Normal University, and Key Laboratory of Multiscale Spin Physics (Beijing Normal University), Ministry of Education, Beijing 100875, China}
\corres{Rong-Hang Chen \ (\textit{email:} chenronghang@csrc.ac.cn)}
\keywords{Grover search \textbar{} amplitude amplification \textbar{} query complexity \textbar{} fixed-point search \textbar{} reversible oracles \textbar{} quantum resource estimation}
\abstract[ABSTRACT]{Grover's algorithm finds a marked item in an unstructured search space with a quadratic reduction in oracle queries. This review examines how the initial probability of a marked outcome and the intended use of the output guide the choice of search procedure. When the output must remain coherent, phase matching can give exact amplification for a known initial probability, while fixed-point search provides a success guarantee given a lower bound. When a measured candidate can be verified, the relevant cost is the expected work to obtain the first verified solution. In the sparse-target limit, early measurement and independent restarts reduce the expected number of Grover iterations by about 12\% relative to measurement at the first success peak, provided that preparation, readout, and verification costs are negligible. We examine how oracle implementation, noise, and spatial access affect search costs, and survey applications in cryptanalysis, adaptive optimization, and amplitude estimation for numerical integration. Experiments on spin, superconducting, and trapped-ion processors illustrate how the choice of marked outcomes and the treatment of discarded trials affect reported success probabilities.}
\maketitle
\section{Introduction}

Let $X$ be a search space of size $N$, and let $f$ be a function which tests whether a candidate satisfies some specified conditions. The goal of the algorithm is to find elements $x\in X$ such that $f(x)=1$. From cryptanalysis to scientific computing, the importance of search motivates the study of low-cost search algorithms. Grover's algorithm uses quantum mechanics to reduce the cost of unstructured search compared with classical methods. When the number $M$ of marked items is known and $M\ll N$, Grover's algorithm uses $O(\sqrt{N/M})$ queries to find a solution with constant probability, whereas classical random sampling requires $\Theta(N/M)$ queries~\citep{Boyer1998}.

Since Grover introduced his algorithm in 1996~\citep{Grover1996}, researchers have studied its optimality for single-target search in the quantum query model~\citep{Zalka1999} and explored its potential applications in many areas. Under what search assumptions does quantum search offer a speedup, and can this speedup be realized in real-world applications? This review examines the questions from both perspectives and identifies open problems which are important today.

Section~\ref{sec:original} introduces the basic search model and the circuit for a Grover iteration. Section~\ref{sec:model} examines the expected cost of finding a verified solution. Section~\ref{sec:algorithms} examines which changes to marking, diffusion, stopping, and access increase the success probability or reduce the expected cost. Section~\ref{sec:applications} follows the search predicate into applications and compares their resource requirements with what small hardware demonstrations measure. Section~\ref{sec:outlook} identifies tests which could connect query savings to time per verified answer.

There are now a number of excellent surveys on Grover's algorithm~\citep{AmbainisSurvey2004,GiriKorepin2017,LongLiu2007}, and we refer readers to them for some details of Grover's algorithm. Also, we will not discuss important topics such as quantum information decoding~\citep{YoshidaKitaev2017} and algorithms for Hamiltonian simulation~\citep{LowChuang2017} in detail.

\section{The basic search model}\label{sec:original}

Table~\ref{tab:notation} summarizes the notation used throughout the review.

\subsection{The reduction of the search space}

Grover originally considered the following question. When we have $N=2^n$ candidate states and start from the uniform superposition
$\ket{s}=H^{\otimes n}\ket{0^n}$, how can we find a unique answer~\citep{Grover1996,Grover1997}? Subsequent work analyzed search with multiple marked items~\citep{Boyer1998} and developed amplitude amplification for more general initial states~\citep{Brassard1998,Brassard2002}. Here we consider a multiple-solution case with a uniform initial state.
Let the function $f:\{0,\ldots,N-1\}\rightarrow\{0,1\}$ mark solutions, and let $\mathcal W=\{x:f(x)=1\}$ contain $M$ solutions. Define
\begin{equation}
p=\frac MN,\qquad
\theta=\arcsin\sqrt p.
\label{eq:notation}
\end{equation}

In the initial state, all marked states have the same amplitude, as do all unmarked states. The insight of the algorithm is that the Grover iteration has a symmetry which preserves equal amplitudes within each group. As a result, we can express all the state vectors in the iterations as superpositions of two standard uniform vectors, the uniform superposition of marked states $\ket{W}=\frac{1}{\sqrt M}\sum_{x\in\mathcal W}\ket{x}$ and the uniform superposition of unmarked states $\ket{R}=\frac{1}{\sqrt{N-M}}\sum_{x\notin\mathcal W}\ket{x}$. So the iterations in the search space are confined to an invariant subspace spanned by these two vectors~\citep{Boyer1998}.
In this basis, the uniform superposition state is
\begin{equation}
\ket{s}=\sqrt p\,\ket{W}+\sqrt{1-p}\,\ket{R}=\sin \theta \ket{W}+\cos \theta \ket{R}.
\end{equation}

Then the process of searching can be reduced to iterations which rotate the state from the initial state $\ket{s}$ toward the $\ket{W}$ state.

\begin{table*}[t]
\centering
\caption{Notation used throughout the review. The cost terms in a given comparison use the same unit.}\label{tab:notation}
\footnotesize
\renewcommand{\arraystretch}{1.13}
\begin{minipage}[t]{.493\textwidth}\vspace{0pt}
\begin{tabularx}{\linewidth}{@{}l@{\hspace{1.2ex}}>{\raggedright\arraybackslash}X@{}}
\toprule
Symbol & Search space and operators \\ \midrule
$n,\ N=2^n$ & Address qubits and number of addresses.\\
$f,\ \mathcal W,\ M$ & Marking predicate, marked set, and its cardinality.\\
$x,\ g_x$ & Candidate address and intermediate result left by the reversible predicate circuit.\\
$H,\ I$ & Single-qubit Hadamard gate and identity on the relevant register.\\
$\Pi_W$ & Projector onto the marked subspace.\\
$C_f,\ O_f$ & Reversible predicate circuit and phase oracle, respectively.\\
$A,\ A^\dagger$ & Coherent preparation and its inverse.\\
$\ket s,\ \ket{s_A}$ & Uniform superposition and general prepared state $A\ket0$.\\
$\ket W,\ \ket R$ & Normalized marked and unmarked components of $\ket s$ for $0<M<N$.\\
$p,\ \theta$ & Initial marked probability and overlap angle, $\sin^2\theta=p$. For uniform input, $p=M/N$.\\
$D,\ D_A,\ G$ & Reflections about $\ket s$ and $\ket{s_A}$, and standard iterate $G=DO_f$.\\
$a_t,\ b_t$ & Amplitudes of each marked and each unmarked basis state after $t$ iterations.\\
$u_t,\ v_t$ & Coordinates in the normalized $(\ket W,\ket R)$ basis.\\
$\mu_t$ & Mean amplitude immediately after marking in iteration $t+1$.\\
$\lambda_\pm$ & Eigenvalues of $G$ on the invariant plane.\\
$\varphi,\ \phi$ & Phases on the marked subspace ($O_{\varphi}$) and prepared state ($S_{\phi}$), respectively.\\
$\lambda,\ \lambda_0$ & Initial marked probability and its lower bound in the original fixed-point plot (Fig.~\ref{fig:ylc}); these correspond to $p$ and $p_{\min}$.\\
$\mu,\ \Delta$ & Marked stationary probability and spectral gap in the Markov-chain walk model.\\
\bottomrule
\end{tabularx}
\end{minipage}\hfill
\begin{minipage}[t]{.493\textwidth}\vspace{0pt}
\begin{tabularx}{\linewidth}{@{}l@{\hspace{1.2ex}}>{\raggedright\arraybackslash}X@{}}
\toprule
Symbol & Stopping, reliability, and cost \\ \midrule
$t,\ \ket{\psi_t},\ P_t$ & Completed iterations, resulting state, and probability of a marked outcome.\\
$t_*,\ T_{\rm G}$ & First peak at real-valued time and chosen integer stopping time for ordinary search.\\
$t_{\rm restart}$ & Run length minimizing expected coherent iterations in the cheap-check, sparse-target limit.\\
$T,\ \alpha$ & Chosen integer endpoint and effective angle in Long's exact search.\\
$p_{\min},\ \delta$ & Lower bound on initial marked probability and upper bound on final failure amplitude in fixed-point search.\\
$r,\ e_r,\ q_r$ & Recursion level, failure probability, and selective target-phase calls at that level.\\
$d,\ \mathsf C_d$ & Odd degree $2t+1$ and first-kind Chebyshev polynomial in the fixed-point response.\\
$w,\ \overline P_w$ & Window length and success averaged over uniform iteration counts $0,\ldots,w-1$.\\
$C_{\rm run}(t)$ & Cost of preparing, running, reading, and checking one attempt of length $t$.\\
$\mathcal C_{\mathrm{oracle}},\ \mathcal C_{\mathrm{diffusion}}$ & Costs of one marking query and one diffusion operation.\\
$\mathcal C_{\mathrm{init}}$ & Initial state preparation cost per attempt.\\
$\mathcal C_{\mathrm{readout/verify}}$ & Combined cost of measuring, processing, and checking the outcome of an attempt.\\
$\mathbb E[\mathcal C(t)]$ & Expected cost to the first verified answer under independent restarts.\\
$\tau_x,\ \tau_{\max}$ & Time to check address $x$ and the longest such time.\\
$\epsilon$ & Error tolerance specified by the task (e.g., relative counting error or additive amplitude-estimation error).\\
\bottomrule
\end{tabularx}
\end{minipage}
\end{table*}

\subsection{The Grover iteration and circuit construction}

We present the construction of the Grover iteration, which is a composition of two reflections corresponding to a rotation in the invariant subspace.
For Grover's algorithm, the standard iteration operation is
\begin{equation}
G=DO_f,
\label{eq:standard-iterate}
\end{equation}
which consists of the diffusion operator $D$ and the $\pi$-phase-flip operator $O_f$.
$O_f=I-2\Pi_W$ (where $\Pi_W=\sum_{x\in\mathcal W}\ket{x}\bra{x}$ is a projector onto the marked subspace) performs a $\pi$ phase flip on each marked basis state. The diffusion operator $D=2\ket{s}\bra{s}-I$ is a reflection about the mean amplitude.
In the case of $M$ solutions ($0<M<N$), when the amplitudes remain symmetric within each of the two groups of basis states, we have
\begin{equation}
\ket{\psi_t}
=
a_t\sum_{x\in\mathcal W}\ket{x}
+
b_t\sum_{x\notin\mathcal W}\ket{x}.
\end{equation}

Here, $a_t$ and $b_t$ denote the amplitudes of each marked and each unmarked basis state, respectively, and satisfy $M|a_t|^2+(N-M)|b_t|^2=1$. The mean amplitude after the $\pi$ phase flip is
\begin{equation}
\mu_t=\frac{-Ma_t+(N-M)b_t}{N}.
\end{equation}

Subsequently, the diffusion operation reflects each amplitude about the mean amplitude.
\begin{equation}
\begin{aligned}
a_{t+1}
&=2\mu_t+a_t
=\left(1-\frac{2M}{N}\right)a_t
+\frac{2(N-M)}{N}b_t,\\
b_{t+1}
&=2\mu_t-b_t
=-\frac{2M}{N}a_t
+\left(1-\frac{2M}{N}\right)b_t.
\end{aligned}
\end{equation}

In the normalized basis $(\ket{W},\ket{R})$, the two coordinates of the state are $u_t=\sqrt M\,a_t$ and $v_t=\sqrt{N-M}\,b_t$. With $\theta=\arcsin\sqrt{M/N}$, the relations above can be rewritten as
\begin{equation}
\begin{aligned}
\begin{pmatrix}
u_{t+1}\\
v_{t+1}
\end{pmatrix}
&=
G
\begin{pmatrix}
u_t\\
v_t
\end{pmatrix},
\\
G&=
\begin{pmatrix}
\cos2\theta&\sin2\theta\\
-\sin2\theta&\cos2\theta
\end{pmatrix},
\\
\lambda_\pm&=\mathrm{e}^{\pm2\mathrm{i}\theta}.
\end{aligned}
\end{equation}

The corresponding eigenvalues are
\begin{equation}
\lambda_\pm
=
1-\frac{2M}{N}
\pm\frac{2\mathrm{i}\sqrt{M(N-M)}}{N}.
\end{equation}

Starting from the uniform initial state $\ket{\psi_0}=\ket{s}=\sin\theta\,\ket{W}+\cos\theta\,\ket{R}$, we have the following evolution.
\begin{equation}
\begin{aligned}
\ket{\psi_t}
&=
\sin\bigl((2t+1)\theta\bigr)\ket{W}
+
\cos\bigl((2t+1)\theta\bigr)\ket{R},\\
P_t^{\mathrm{G}}
&=
M|a_t|^2
=
\sin^2\bigl((2t+1)\theta\bigr).
\end{aligned}
\label{eq:grover}
\end{equation}

This result can also be illustrated by considering the geometry of rotations in the two-dimensional invariant subspace. By viewing $O_f$ as a reflection about the state $\ket{R}$ and $D$ as a reflection about the mean amplitude, we can obtain the same result $P_t^{\mathrm{G}}=\sin^2\bigl((2t+1)\theta\bigr)$~\citep{Jozsa1999}.

\begin{figure*}[t]
  \centering
  \includegraphics[width=.90\linewidth]{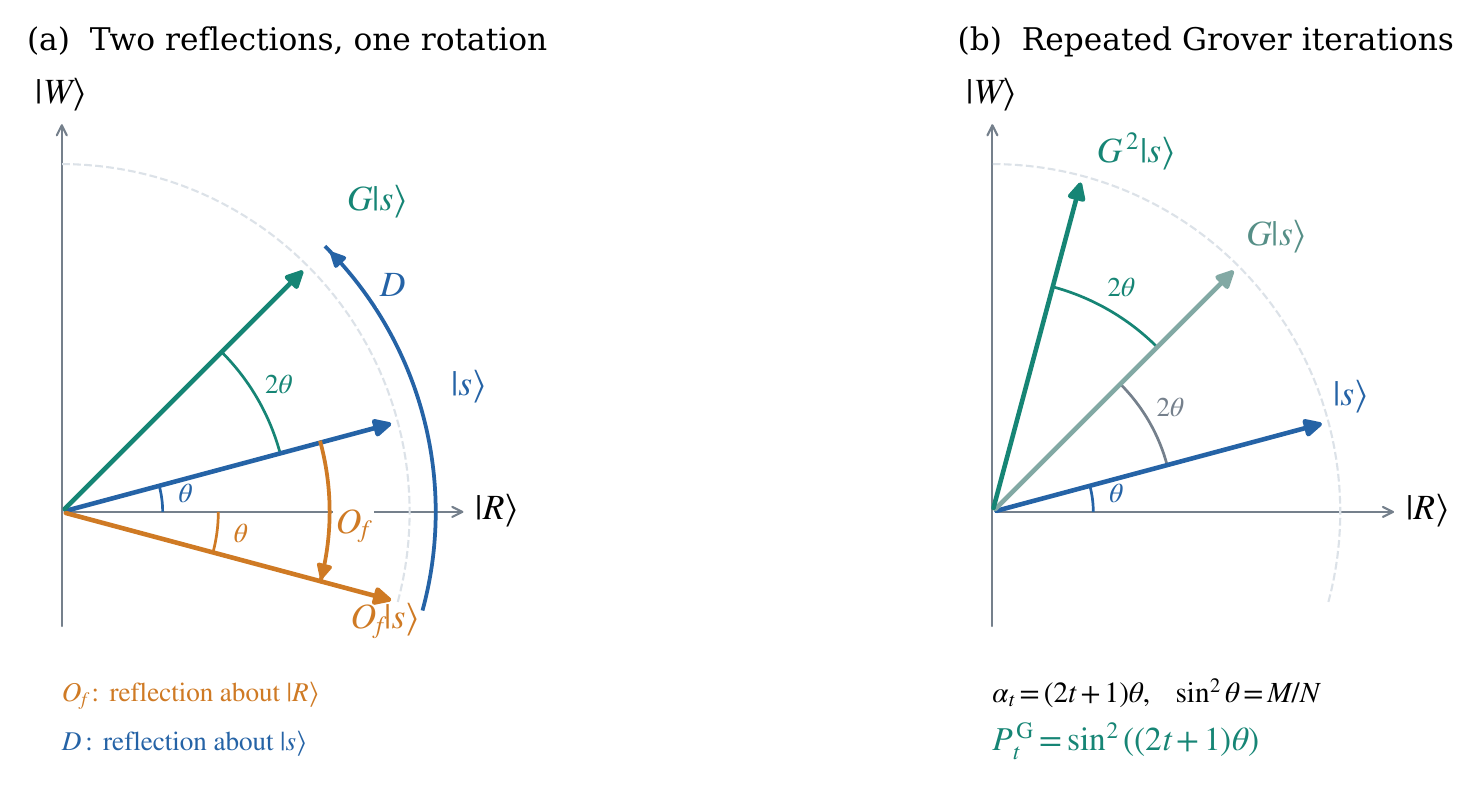}
  \caption{In the above two-dimensional plane, $O_f$ preserves the $\ket{R}$ component and reverses the sign of the $\ket{W}$ component. Thus, $O_f$ is a reflection about the $\ket{R}$ axis. The diffusion operator $D$ reflects about the $\ket{s}$ axis. Since the angle between the two axes is $\theta$, the composition $DO_f$ rotates the search state by $2\theta$ in each iteration. The initial angle is $\theta$, which leads to $(2t+1)\theta$ in the expression for the success probability.}\label{fig:rotation}
\end{figure*}

When $M$ is known, we can choose
\begin{equation}
T_{\mathrm G}=\left\lfloor\frac{\pi}{4\theta}\right\rfloor,
\end{equation}
near the first maximum of the success probability,
where $1-P_{T_{\mathrm G}}^{\mathrm{G}}\le M/N$. When $M\ll N$,
\begin{equation}
T_{\mathrm G}\simeq \frac{\pi}{4}\sqrt{\frac NM}.
\label{eq:first-peak}
\end{equation}

When $M$ is unknown, the optimal iteration number cannot be determined directly. But the randomized strategy proposed by BBHT can still realise an expected query complexity of $O(\sqrt{N/M})$ for $M\ge1$~\citep{Boyer1998}.

As we have discussed above, an iteration can be decomposed into a phase flip and a diffusion operation. To achieve this in a quantum circuit, the preparation of the initial state, phase marking, and the diffusion operation must be decomposed into compositions of quantum gates.

In a search space of size $N=2^n$, the uniform initial state can be prepared by applying a Walsh--Hadamard gate to the all-zero state.
\begin{equation}
\ket{s}=H^{\otimes n}\ket{0^n}.
\end{equation}

Thus, the preparation needs $n$ single-qubit gates. When parallel operations are allowed, they can be accomplished in a single circuit layer.

The diffusion operator can be written as
\begin{equation}
D
=
2\ket{s} \bra{s}-I
=
H^{\otimes n}
\bigl(2\ket{0^n}\bra{0^n}-I\bigr)
H^{\otimes n}.
\end{equation}

The multi-controlled $Z$ gate,
\begin{equation}
C^{n-1}Z=I-2\ket{1^n}\bra{1^n},
\end{equation}
flips the phase of the all-ones state.
The phase flip on the all-zero basis state can be achieved as a composition of $X$ gates and a multi-controlled $Z$ gate on the all-ones basis state.
\begin{equation}
D=
-\,H^{\otimes n}X^{\otimes n}
C^{n-1}Z
X^{\otimes n}H^{\otimes n}.
\end{equation}

In the standard Grover search circuit, an overall global negative phase does not have an effect on the probability of a measurement result. The multi-controlled $Z$ gate can be further decomposed into Toffoli gates, CNOT gates, and single-qubit phase gates. Thus, we decompose the diffusion operator into a composition of multi-controlled gates. The search cost of this decomposition can be estimated from its gate count, circuit depth, and number of ancillary qubits. Under a gate set consisting of arbitrary single-qubit gates and CNOT gates, its decomposition only needs $O(n)$ gates with one ancilla qubit whose initial state is the all-zero state~\citep{Barenco1995}.

To implement phase marking, we first construct a reversible circuit for the Boolean predicate $f$~\citep{Meuli2019}. Let the reversible classical circuit $C_f$ write its predicate value into an ancilla qubit and potentially leave an intermediate result.
\begin{equation}
C_f\ket{x}\ket{0^a}\ket{0}
=
\ket{x}\ket{g_x}\ket{f(x)}.
\end{equation}

We then apply the $Z$ gate to the output qubit and apply the inverse circuit $C_f^\dagger$, yielding
\begin{equation}
\begin{aligned}
\ket{x}\ket{0^a}\ket{0}
&\xrightarrow{\,C_f\,}
\ket{x}\ket{g_x}\ket{f(x)}\\
&\xrightarrow{\,Z\,}
(-1)^{f(x)}\ket{x}\ket{g_x}\ket{f(x)}\\
&\xrightarrow{\,C_f^\dagger\,}
(-1)^{f(x)}\ket{x}\ket{0^a}\ket{0}.
\end{aligned}
\end{equation}

This compute--phase-mark--uncompute process gives us the operator $O_f$ which we need and recovers the initial states of the ancillary registers. The registers retain no information about $x$, which prevents entanglement from interfering with further computation.
Then, when the ancilla qubits are initialized in the all-zero state, we have
\begin{equation}
C_f^\dagger Z_{\mathrm{out}}C_f\bigl(\ket{\psi}\ket{0^{a+1}}\bigr)=(O_f\ket{\psi})\ket{0^{a+1}}.
\end{equation}

More generally, BHMT introduced the idea that the initial state could be prepared by a more general unitary operator $A$, such that
$\ket{s_A}=A\ket{0^n}$~\citep{Brassard2002}. In this case, phase marking is still determined by $f$, and the reflection about the initial state becomes
\begin{equation}
D_A=A(2\ket{0^n}\bra{0^n}-I)A^\dagger.
\end{equation}

\FloatBarrier
\section{The measures of search cost}\label{sec:model}
For the standard Grover algorithm, the cost of a single run can be decomposed into the following components.
\begin{equation}
\begin{aligned}
C_{\mathrm{run}}(t)
&=
\mathcal{C}_{\mathrm{init}}+
t\bigl(\mathcal{C}_{\mathrm{oracle}}+\mathcal{C}_{\mathrm{diffusion}}\bigr)\\
&\quad +\mathcal{C}_{\mathrm{readout/verify}}
.
\end{aligned}
\end{equation}

Here, $t$ denotes the number of Grover iterations, $\mathcal{C}_{\mathrm{oracle}}+\mathcal{C}_{\mathrm{diffusion}}$ is the cost of one iteration, and $\mathcal{C}_{\mathrm{init}}$ is the cost of preparing the initial state. The term $\mathcal{C}_{\mathrm{readout/verify}}$ covers measurement, classical postprocessing, and verification of the result.

For a given implementation, suppose that each run succeeds with probability $P_t>0$, that verification reliably determines whether it has succeeded, and that the search restarts independently after each failure. The number of runs up to and including the first success follows a geometric distribution with mean $1/P_t$. The expected total cost is therefore
\begin{equation}
\mathbb E[\mathcal{C}(t)]
=
\frac{C_{\mathrm{run}}(t)}{P_t}.
\label{eq:expected}
\end{equation}

Both the numerator and the denominator depend on $t$. More iterations can raise the success probability, but they also make each run more expensive. Choosing $t$ thus involves a trade-off between the cost per run and its probability of success. To find a verified solution at minimum expected cost, we should choose the value of $t$ which minimizes $\mathbb E[\mathcal{C}(t)]$.

When $M/N\ll1$ and the costs of state preparation, readout, and verification are negligible, $C_{\mathrm{run}}(t)$ is proportional to $t$. Boyer et al. showed that minimizing
\[
\frac{t}{\sin^2\bigl((2t+1)\theta\bigr)}
\]
gives the asymptotically optimal run length $t_{\mathrm{restart}}\simeq0.583\sqrt{N/M}$, with a single-run success probability of approximately $0.845$~\citep{Boyer1998}. At that point,
\begin{equation}
\frac{t_{\mathrm{restart}}}{P_{t_{\mathrm{restart}}}^{\mathrm{G}}}\simeq0.690\sqrt{\frac NM}
\quad<\quad
\frac{\pi}{4}\sqrt{\frac NM}\simeq0.785\sqrt{\frac NM}.
\label{eq:restart}
\end{equation}

The right-hand side corresponds to the standard choice $t\approx(\pi/4)\sqrt{N/M}$, for which a single run succeeds with probability close to one. Accepting a failure probability of about $15\%$ in exchange for shorter runs reduces the expected number of iterations to the first success by about $12\%$.

The same expected-cost calculation applies to classical search. If candidates are sampled independently and uniformly from $X$ with replacement, each draw succeeds with probability $M/N$. The expected number of draws up to and including the first success is $N/M$. If drawing one candidate and checking it with $f$ costs $\mathcal{C}_{\mathrm{cl}}$, the expected classical cost is $(N/M)\,\mathcal{C}_{\mathrm{cl}}$. This should be compared with the expected quantum cost $C_{\mathrm{run}}(t)/P_t$ in the same unit. The quantity $0.690\sqrt{N/M}$ above counts Grover iterations until the first success. Converting this count to gates or elapsed time requires the cost of each iteration and the overhead per run. In the marking circuit of the previous section, for example, we compute $f$ into an ancilla, flip the phase, and uncompute the intermediate data. Each iteration also incurs the diffusion cost $\mathcal{C}_{\mathrm{diffusion}}$, and each run incurs $\mathcal{C}_{\mathrm{init}}$ and $\mathcal{C}_{\mathrm{readout/verify}}$. Whether one quantum marking operation costs more or less than one classical check depends on the implementations and the chosen resource unit. Query counts alone therefore do not determine which implementation costs less.

A more detailed estimate starts by specifying the computational model, including the available gate set, the number and initial states of the ancillas, and whether mid-circuit measurement and classical feedback are allowed. We can then count gates, circuit depth, and qubits within that model. These quantities measure different resources, as becomes particularly clear when a failed run must be repeated.

\begin{itemize}
\item \textbf{Gate count.} The number of elementary gates, or of $T$ gates when these are especially costly in fault-tolerant computation, measures cumulative work. Gates add up over the $t$ iterations in one run and over repeated attempts. The expected total is the count for one run multiplied by $1/P_t$.
\item \textbf{Circuit depth.} Depth counts the sequential layers which remain when gates on disjoint qubits are scheduled in parallel. It can be smaller than the gate count. To translate depth into elapsed time, we must account for the physical durations of gates and measurements and for hardware or control constraints on parallel execution. The $t$ Grover iterations are sequential, and for serial retries the expected elapsed time is the time for one run multiplied by $1/P_t$.
\item \textbf{Qubit count.} Qubits, including the ancillas used to compute and uncompute $f$, are a reusable space resource. An ancilla restored by uncomputation can be used again within the same run. After a failed attempt, the same qubits can be reset for the next one, so the number of qubits required is not multiplied by $1/P_t$.
\end{itemize}

An example is the work of Grassl et al. (2016), who performed a detailed logical resource estimation for Grover search over AES keys, considering the number of Grover iterations, the total $T$-gate count, the number of logical qubits, and the overall circuit depth~\citep{Grassl2016}. This shows that when we consider quantum speedup, we should compare the quantum and classical algorithms in terms of the cost of a single predicate evaluation, initial preparation, parallel resources, and so on.

\providecommand{\modelnumber}{\ref{sec:model}}
\providecommand{\rotationnumber}{\eqref{eq:grover}}
\providecommand{\costnumber}{\eqref{eq:expected}}
\section{Optimizing Grover search}\label{sec:algorithms}

In Grover's original search algorithm, the oracle $O_f$ changes the sign of each marked amplitude and the diffusion operator $D$ reflects about the uniform state. Their product $G=DO_f$ transfers amplitude to the marked subspace through interference~\citep{Grover1996,Grover1997}\label{use:C024}. Which changes to these operations are worthwhile depends on how the result will be used. For a prepared state $\ket{s_A}=A\ket0$, let $p=\|\Pi_W\ket{s_A}\|^2$ be the initial success probability. A subsequent coherent calculation may require the register to lie entirely in the marked subspace. When $p$ is known, the phases can be calibrated for that endpoint. When only a lower bound on $p$ is available, a fixed-point sequence can bound the final failure probability throughout the allowed interval. If a measured address can be verified and the search restarted, Section~\modelnumber{} gives a different objective, the expected cost per verified solution. Table~\ref{tab:choice} relates these choices to the information available before the run.

\begin{table*}[t]
\centering\small
\caption{Choosing a procedure by the information available before a run. All rows assume ideal operations. Query bounds omit constant factors.}\label{tab:choice}
\renewcommand{\arraystretch}{1.13}
\begin{tabularx}{\textwidth}{@{}>{\raggedright\arraybackslash}p{34mm}>{\raggedright\arraybackslash}p{32mm}>{\raggedright\arraybackslash}X >{\raggedright\arraybackslash}p{42mm}@{}}
\toprule Procedure & Information about $p$ & Result or stopping criterion & Resource to count \\ \midrule
Ordinary search~\citep{Boyer1998}\label{use:C025} & Known $p$ for timing & Measure at the integer nearest the first peak. Rounding can leave a nonzero failure probability. & One clean XOR-oracle query by phase kickback.\\
Exact amplitude amplification~\citep{Long2001,Brassard2002}\label{use:C026} & Known $p>0$ & Unit success probability after a sufficient, calibrated number of iterations. & Phase synthesis and calibration.\\
Fixed-point sequence~\citep{Yoder2014}\label{use:C027} & Lower bound $p_{\min}>0$ & Final failure probability at most $\delta^2$ for every $p\geq p_{\min}$. & Sequence length set by the lower bound and error tolerance.\\
Randomized iteration counts~\citep{Boyer1998}\label{use:C028} & Unknown $M>0$ & A verified candidate after $O(\sqrt{N/M})$ queries in expectation. & Restarts and candidate checks.\\
Fixed-length restarts~\citep{Boyer1998}\label{use:C029} & Known $p$ for tuning & Choose the run length to minimize the expected cost per verified solution. & Preparation, iterations, and verification on each attempt.\\
\bottomrule
\end{tabularx}
\end{table*}

\subsection{Target marking and phase matching}\label{sec:phase-pair}

The marking operation leaves the probability of a marked outcome unchanged. It writes a relative phase which the next operation can convert into a change in amplitude. To vary the two operations independently, let $O_{\varphi}$ shift the phase of the marked subspace and $S_{\phi}$ shift that of the prepared state $\ket{s_A}=A\ket0$, with
\begin{align}
 O_{\varphi}&=I+(\mathrm e^{\mathrm i\varphi}-1)\Pi_W,\nonumber\\
 S_{\phi}&=I+(\mathrm e^{\mathrm i\phi}-1)\ket{s_A}\bra{s_A}.
 \label{eq:selective-v}
\end{align}
For a uniform prepared state, $-S_\pi O_\pi$ recovers the standard Grover iteration. How closely must the two phases match to sustain amplification?

\begin{figure}[t]
\centering\includegraphics[width=.78\linewidth]{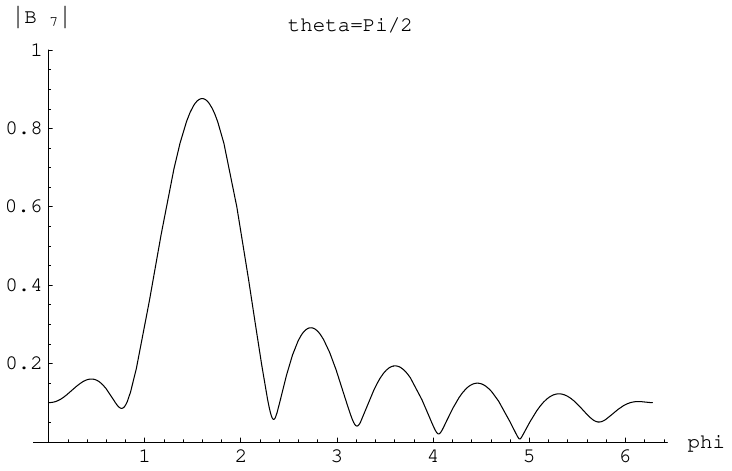}
\caption{Marked amplitude $|B_7|$ after seven iterations versus target phase $\varphi$ (source $\phi$), with prepared-state phase $\phi=\pi/2$ (source $\theta$). The success probability is $|B_7|^2$. Reprinted from \href{https://www.sciencedirect.com/journal/physics-letters-a}{\emph{Physics Letters A}}, Vol.~262, Gui Lu Long, Yan Song Li, Wei Lin Zhang, and Li Niu, ``Phase matching in quantum searching,'' pp.~27--34, Fig.~1~\citep{LongPhase1999}\label{use:C030}, Copyright (1999), with permission from Elsevier. This figure is excluded from the article's Creative Commons licence.}\label{fig:scan}
\end{figure}

The small-overlap analysis  by Long et al. shows why equal phases work for a weak initial marked amplitude. At equal nonzero phases, successive contributions to that amplitude add constructively during the initial amplification. A sufficiently large mismatch causes cancellations. In the single-target example with $N=100$ in Fig.~\ref{fig:scan}, the marked amplitude after seven iterations has its largest peak near the matched setting and smaller peaks away from it~\citep{LongPhase1999}\label{use:C031}.

For any initial success probability $0<p<1$, the phase relation can be derived from the two-dimensional iterate. The arbitrary-phase analysis  by H{\o}yer represents it in the basis formed by the normalized marked and unmarked projections of $\ket{s_A}$. By Theorem~1, for $\phi\not\equiv\pi\pmod{2\pi}$ the iterate has equal diagonal entries in this basis precisely when its phases satisfy
\begin{equation}
 \begin{aligned}
 \mathrm e^{\mathrm i\varphi}
   &=\frac{p+(1-p)\mathrm e^{\mathrm i\phi}}
           {1-p+p\,\mathrm e^{\mathrm i\phi}},\\
 \tan(\varphi/2)&=(1-2p)\tan(\phi/2).
 \end{aligned}
 \label{eq:hoyer-v}
\end{equation}
When the condition holds, a change of basis phases and removal of a global phase put the iterate in the form of a real rotation. For small $p$ and fixed $\phi\ne\pi$, the factor $1-2p$ approaches one, so the two phase settings approach equality modulo $2\pi$. At $p=1/8$, however, $\phi=\pi/2$ gives $\varphi=2\arctan(3/4)$. Section~\ref{sec:integer-v} uses an endpoint condition  proposed by Long to choose a common phase so that the unmarked amplitude vanishes after a specified number of iterations~\citep{Hoyer2000,Long2001}\label{use:C032}.

The effect of a large mismatch is visible in a two-qubit nuclear magnetic resonance experiment  reported by Long et al. With the same marked state, a pair of $\pi/2$ shifts amplified its population, whereas the mismatched shifts $\pi/2$ and $3\pi/2$ gave a much lower success probability~\citep{LongNMR2001}\label{use:C092}.

\subsection{From inversion about the mean to general amplitude amplification and fixed-point search}\label{sec:fixedpoint}

The projector in Eq.~\eqref{eq:selective-v} also identifies the reflection needed when the prepared state is nonuniform. For the uniform state, diffusion inverts the basis amplitudes about their arithmetic mean. For a state $\ket{s_A}=A\ket0$ prepared by a unitary algorithm without intermediate measurements, the amplitude-amplification construction  of Brassard et al. reflects about $\ket{s_A}$. Its iterate is~\citep{Brassard2002}\label{use:C034}
\begin{equation}
 Q=-A S_0 A^\dagger O_f,\qquad S_0=I-2\ket0\bra0 .
 \label{eq:bhmt-iterate}
\end{equation}
Here $O_f=I-2\Pi_W$ flips the sign of the marked component, and $-A S_0 A^\dagger$ implements the reflection about the prepared state. For $0<p<1$, the normalized marked and unmarked projections of $\ket{s_A}$ span an invariant plane. Within it, Eq.~\rotationnumber{} holds with $\theta=\arcsin\sqrt p$, even when individual marked items have unequal amplitudes. For known $p$, a suitable number of iterations therefore gives constant success probability using $O(1/\sqrt p)$ applications of $A$ and $A^\dagger$.

If only the input state changes and diffusion still reflects about the uniform state, the maximum success probability also depends on the amplitude distributions within the marked and unmarked groups. Their means and variances enter the arbitrary-input analysis  of Biham et al.~\citep{Biham1999}\label{use:C035}. When the reflection follows the preparation, the initial overlap sets the iteration scale. This dependence is already apparent in the single-target construction  developed by Grover. Starting from $U\ket s$ with marked state $\ket w$, the iteration count scales as $1/|\langle w|U|s\rangle|$ when both $U$ and its inverse are available~\citep{Grover1998a}\label{use:C036}. For the full marked subspace in Eq.~\eqref{eq:bhmt-iterate}, the corresponding overlap is $\sqrt p$.

If only a lower bound on $p$ is available, the rotation angle is uncertain. A run long enough to reach the first peak for one input can overshoot it for another. The recursive fixed-point construction  proposed by Grover suppresses this overshoot by applying $\pi/3$ phase shifts to the initial basis state $\ket0$ ($R_0$) and the marked subspace ($R_W$). Starting with $U_0=A$, each new level uses the previous transformation and its inverse. Its failure probability $e_r$ and number of selective marking operations $q_r$ obey~\citep{Grover2005}\label{use:C037}
\begin{equation}
 \begin{aligned}
 U_{r+1}&=U_r R_0 U_r^\dagger R_W U_r,\\
 e_{r+1}&=e_r^3,\qquad e_r=(1-p)^{3^r},\\
 q_r&=(3^r-1)/2 .
 \end{aligned}
 \label{eq:pi3-v}
\end{equation}
For example, if $p=0.9$, one recursion reduces the failure probability from $0.1$ to $0.001$. Figure~\ref{fig:grover-fixed} illustrates the motion near the marked state. Written in terms of marking operations, the failure probability is $(1-p)^{2q_r+1}$. At small $p$, reducing this to a fixed tolerance takes order $1/p$ such operations.

\par\smallskip\noindent\begin{minipage}{\columnwidth}\centering
\includegraphics[width=.94\linewidth]{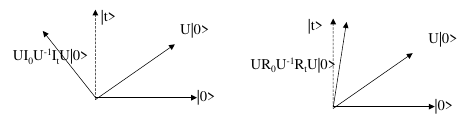}
\captionof{figure}{One amplification step near a target. Ordinary reflections carry the state past $\ket t$ (left). The recursive $\pi/3$ step moves it closer (right). Reprinted with permission from Fig.~1 of L. K. Grover, \href{https://doi.org/10.1103/PhysRevLett.95.150501}{\emph{Phys. Rev. Lett.} 95, 150501 (2005)}~\citep{Grover2005}\label{use:C156}. Copyright 2005 by the American Physical Society.}\label{fig:grover-fixed}
\end{minipage}\par\smallskip

A nuclear magnetic resonance experiment  by Xiao and Jones tested this recursion with one or two marked items among four. For one marked item, the measured signal at the third recursion level fell below the ideal prediction~\citep{Xiao2005}\label{use:C093}.

A sequence with a different phase pair at each step can retain the fixed-point guarantee and recover the square-root dependence on the lower bound $p_{\min}$. The Chebyshev construction  of Yoder et al. chooses the phases to bound the final unmarked amplitude for every admissible $p$. For $t$ generalized iterations, write $d=2t+1$ for the polynomial degree and $0<\delta<1$ for the allowed failure-amplitude magnitude. With $c=\cosh[\operatorname{arcosh}(1/\delta)/d]$, the final success probability is~\citep{Yoder2014}\label{use:C038}
\begin{equation}
 P_t^{\rm FP}(p)=1-\delta^2\mathsf C_d^2\!\left(c\sqrt{1-p}\right),
 \label{eq:ylc-v}
\end{equation}
Here $\mathsf C_d$ is a Chebyshev polynomial of the first kind. When $p\geq 1-c^{-2}$, its argument lies in $[0,1]$, where $|\mathsf C_d|\leq 1$. Choosing $d$ so that $1-c^{-2}\leq p_{\min}$ therefore guarantees success of at least $1-\delta^2$ for every $p\geq p_{\min}$. In Fig.~\ref{fig:ylc}, the source denotes $d$ by $L$ and counts $d-1=2t$ reversible Boolean-oracle calls. In these units, the cost is $O(\log(2/\delta)/\sqrt{p_{\min}})$. The thick curves show the final success as $p$ varies across the guaranteed interval. The guarantee concerns the completed sequence and allows intermediate success probabilities to decrease.

\par\smallskip\noindent\begin{minipage}{\columnwidth}\centering
\includegraphics[width=.99\linewidth]{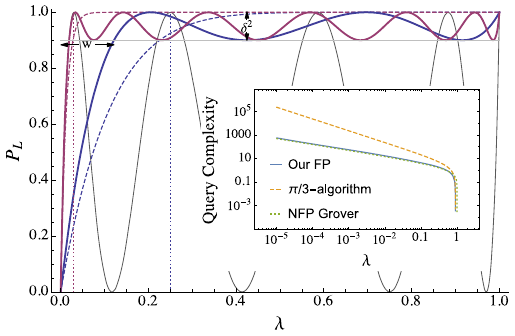}
\captionof{figure}{Final success probability $P_L$ versus initial success probability $\lambda=p$. For a success floor of 0.9, the fixed-point sequences (thick solid lines) require 4 queries for $\lambda_0=0.25$ (blue) and 12 for $\lambda_0=0.03$ (red). The $\pi/3$ sequences (dashed) require 8 and 80, respectively. Vertical dotted lines mark the two lower bounds. The thin black curve shows ordinary search with 8 queries. The inset compares query counts. Reprinted with permission from Fig.~1 of T. J. Yoder, G. H. Low, and I. L. Chuang, \href{https://doi.org/10.1103/PhysRevLett.113.210501}{\emph{Phys. Rev. Lett.} 113, 210501 (2014)}~\citep{Yoder2014}\label{use:C033}. Copyright 2014 by the American Physical Society.}\label{fig:ylc}
\end{minipage}\par\smallskip

A numerical phase search  by Toyama et al. illustrates what six phase pairs can accomplish over one particular interval. For marked fractions between $0.1$ and $1$, the reported success probabilities range from $0.998$ to $1$~\citep{Toyama2008}\label{use:C039}. Equation~\eqref{eq:ylc-v} provides an analytic choice of degree for a prescribed lower bound and failure tolerance~\citep{Yoder2014}\label{use:C040}.

The polynomial in Eq.~\eqref{eq:ylc-v} connects this phase design to quantum signal processing. In the eigenphase construction  of Low and Chuang, single-qubit rotations interleaved with controlled uses of a signal unitary transform its eigenphases~\citep{LowChuang2017}\label{use:C041}. Quantum singular value transformation  as formulated by Gily{\'e}n et al. applies a polynomial satisfying the required parity and boundedness conditions to the singular values of a matrix encoded in a block of a unitary. Fixed-point amplitude amplification is one application~\citep{Gilyen2019}\label{use:C042}. In the single-target search example  studied by Martyn et al., the block has one relevant singular value, the initial overlap $\sqrt p$~\citep{Martyn2021}\label{use:C043}. When $p$ is known exactly, one can choose phases to reach the marked subspace after a specified integer number of iterations.

\subsection{Choosing the iteration count for exact search}\label{sec:integer-v}

For a uniform initial state and a known marked fraction $p=M/N=\sin^2\theta$, the rotation law  analyzed by Boyer et al. gives $P_t^{\mathrm G}=\sin^2((2t+1)\theta)$. The first peak occurs at $t_*=\pi/(4\theta)-1/2$ if $t$ is treated as continuous. Measuring at the nearest integer generally leaves some amplitude in the unmarked subspace~\citep{Boyer1998}\label{use:C044}. This residual amplitude matters if a subsequent coherent calculation requires the entire state to lie in the marked subspace.

The exact-search construction  proposed by Long removes this residual amplitude for a database of known size $N$ with one marked item. The address is unknown, but uniform preparation fixes $p=1/N$. Both the marked state and the prepared state must admit tunable phase shifts. The construction sets $\varphi=\phi$ in Eq.~\eqref{eq:selective-v} and uses that same phase at every iteration. Its value is chosen so that the state reaches the target after precisely $T=J+1$ iterations in the paper's notation. The effective angle $\alpha$ in Table~\ref{tab:notation} corresponds to Long's $\beta'$ and gives a Bloch-sphere rotation of $4\alpha$ per iteration. For a positive integer $T$ satisfying $\sin[\pi/(4T+2)]\leq\sqrt p$, the calibration is~\citep{Long2001}\label{use:C046}
\begin{align}
 \sin\alpha &= \sqrt p\,\sin(\phi/2), \qquad (2T+1)\alpha=\pi/2,\nonumber\\
 \phi &= 2\arcsin\!\left(\frac{\sin[\pi/(4T+2)]}{\sqrt p}\right).
 \label{eq:long-v}
\end{align}

For $N=8$, the first peak of standard search falls at $t_*\simeq1.67$. At the nearest integer, $T=2$, it succeeds with probability $121/128$. Choosing $\phi/\pi\simeq0.677007$ gives a smaller first-step success probability ($0.66578$ versus $0.78125$), yet the unrounded phase makes the unmarked amplitude vanish at the second step. Table~\ref{tab:long-endpoints} gives the corresponding comparisons for other database sizes. Figure~S2(a) shows how success varies when the phase stays calibrated for $p=1/8$ and the initial probability changes.

\par\smallskip\noindent\begin{minipage}{\columnwidth}
\captionof{table}{Single-target search after $T$ iterations. The iteration counts and rounded phases are from Table~II~\citep{Long2001}\label{use:C157}. Standard-search probabilities follow from the rotation law~\citep{Boyer1998}. Exact success uses the unrounded phase in Eq.~\eqref{eq:long-v}.}\label{tab:long-endpoints}
\centering\small
\begin{tabular*}{\linewidth}{@{\extracolsep{\fill}}rrrrr@{}}
\toprule
$N$ & $T$ & $\phi/\pi$ & Standard $P_T$ & Exact $P_T$\\
\midrule
4 & 1 & 1.000000 & 1.00000 & 1\\
8 & 2 & 0.677007 & 0.94531 & 1\\
16 & 3 & 0.698709 & 0.96132 & 1\\
100 & 8 & 0.748018 & 0.98266 & 1\\
\bottomrule
\end{tabular*}
\end{minipage}\par\smallskip

An exact endpoint at the same iteration count can have a different query cost. The optimality bound for standard single-target search  proved by Zalka counts queries to the standard oracle~\citep{Zalka1999}\label{use:C045}. If the available oracle implements the clean XOR query $U_f\ket{x,b}=\ket{x,b\oplus f(x)}$, preparing its output qubit in $\ket{-}$ implements standard $\pi$ marking by phase kickback in one query. To apply an arbitrary target phase, one can compute the predicate into an ancilla, shift its phase, and uncompute the predicate. That implementation uses two Boolean queries per generalized iteration~\citep{Long2001,Yoder2014}\label{use:C047}.

The preparation and diffusion operations also provide control over the endpoint. For known $p$, exact amplitude amplification  of Brassard et al. can reduce the initial success probability to $\sin^2[\pi/(4T+2)]$ using an ancilla, so that standard reflections reach the marked subspace in $T$ steps. Alternatively, it can retain the original preparation and tune the two selective phases only in the final iteration~\citep{Brassard2002}\label{use:C048}. If the oracle permits only a sign flip, deterministic two-parameter search  proposed by Roy et al. keeps the marking operation fixed and alternates two phases in the diffusion operator. For known $0<p=M/N\leq1/4$ and uniform preparation, it reaches the marked subspace with certainty in at most one iteration more than the nearest-integer choice for standard search~\citep{Roy2022}\label{use:C049}.

\subsection{Measurement, candidate verification, and restart}\label{sec:measurement-v}

If the output is a classical address, one can measure the search register, evaluate the predicate on the candidate, and restart after a failed check. For independent attempts of the same length $t$, with a reliable check and $P_t>0$, Eq.~\eqref{eq:expected} gives an expected cost of $C_{\rm run}(t)/P_t$ per verified solution. If the number of targets $M$ is unknown, so is the rotation angle which determines when to measure. The randomized search  of Boyer et al. chooses the iteration count $t$ uniformly from $0,\ldots,w-1$. For $0<M<N$ and a positive integer $w$, the mean success probability is~\citep{Boyer1998}\label{use:C050}
\begin{equation}
 \overline P_w=\frac12-\frac{\sin(4w\theta)}{4w\sin(2\theta)} .
 \label{eq:bbht-v}
\end{equation}
Once $w\geq1/\sin(2\theta)$, this probability is at least $1/4$. After a failed check, the algorithm prepares a fresh state and increases the window geometrically up to order $\sqrt N$. This gives an expected query count of $O(\sqrt{N/M})$ for $0<M\leq 3N/4$. For $M>3N/4$, uniform sampling succeeds in constant expected time, and for $M=N$ the first sample succeeds. If $M=0$ is possible, the search needs a cutoff to report that it found no solution~\citep{Boyer1998}\label{use:C051}.

Two kinds of error affect this decision. First, a query budget can expire while a target remains undiscovered. To bound this probability by $\epsilon$, the small-error algorithm  of Buhrman et al. tries exact searches for successive small values of $M$, then repeats shorter searches to cover larger values. For $0<\epsilon\leq1/2$ it uses $O(\sqrt{N\log(1/\epsilon)})$ queries~\citep{Buhrman1999}\label{use:C052}. Second, the predicate evaluation itself may err. Given coherent access to bounded-error checking procedures and their inverses, the search on bounded-error inputs  by H{\o}yer et al. interleaves amplification with error reduction. If a target exists, $O(\sqrt N)$ calls to the base procedures suffice to find one with constant success probability~\citep{HoyerMosca2003}\label{use:C053}.

When the goal is a single verified address and $M$ is known, the expected-cost analysis of Section~\modelnumber{} gives an optimal stopping time which can precede the first success peak~\citep{Boyer1998}\label{use:C057}. With $k$ processors searching independently for $t$ iterations each  as considered by Gingrich et al., a batch succeeds with probability $1-(1-P_t)^k$. Ignoring overhead, the mean waiting time in parallel iteration steps is $t/[1-(1-P_t)^k]$, while each batch uses $kt$ iterations in total~\citep{Gingrich2000}\label{use:C058}. Preparation and verification costs enter the run cost in Eq.~\costnumber{} and may shift the optimal stopping time.

\begin{figure}[t]
\centering\includegraphics[width=.98\linewidth]{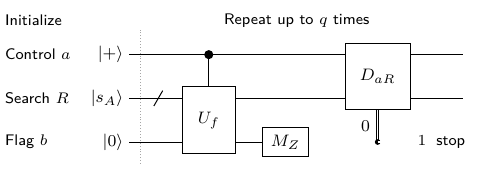}
\caption{Measurement-based fixed-point search. $M_Z$ measures the flag $b$. On outcome 1, read $R$ and stop. On outcome 0, $D_{aR}$ reflects the control and search registers about $\ket{+}\ket{s_A}$. Circuit drawn from the algorithm  of Tulsi et al.~\citep{TulsiFixed2006}\label{use:C059}.}\label{fig:flag}
\end{figure}

The preceding strategies measure the search register after a chosen number of iterations. Measurement-based fixed-point search  introduced by Tulsi et al. can stop during a run. In Fig.~\ref{fig:flag}, the control ancilla is prepared in $\ket{+}$ and the search register in $\ket{s_A}=A\ket{0}$. The query flips the flag only when the control is 1 and the candidate is marked. On a zero outcome, the algorithm reflects the two remaining registers about $\ket{+}\ket{s_A}$. After the last such reflection, it reads the search register even if the flag has never fired. The resulting failure probability is $(1-p)^{2q+1}$ for every integer query cap $q\geq0$, extending the discrete budgets of Eq.~\eqref{eq:pi3-v}. At a fixed failure tolerance, the cap still scales as $1/p$ for small $p$~\citep{TulsiFixed2006}\label{use:C060}.

Early termination changes the mean query count per run. With initial failure probability $u=1-p<1$ and a cap of $q\geq1$ queries, this mean is~\citep{TulsiFixed2006}\label{use:C158}
\begin{equation}
 \mathbb E[Q_{\rm used}]=1+\frac{1-u^{2q-2}}{2(1-u)} .
 \label{eq:flag-cost}
\end{equation}
At $q=4$ and $u=1/2$, the mean is $127/64$ queries. Figure~\ref{fig:flag-cost} compares three procedures at the same failure probability $u^9$. The coherent $\pi/3$ sequence uses four queries. Classical sampling tests up to eight independent candidates and returns a fresh candidate if all eight fail, giving a mean of $\sum_{j=0}^{7}u^j$ tests. Above the crossover at $u\simeq0.4962$, the flagged circuit uses fewer queries on average than classical sampling.

\par\smallskip\noindent\begin{minipage}{\columnwidth}\centering
\includegraphics[width=.97\linewidth]{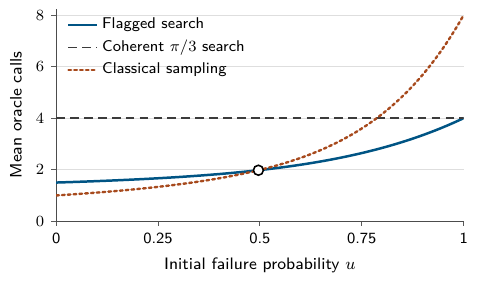}
\captionof{figure}{Mean oracle calls per run versus initial failure probability $u$ at $q=4$. The flagged and classical curves are calculated from Eqs.~(9) and (10) of Ref.~\citep{TulsiFixed2006}\label{use:C159}. The open circle marks their crossover. Counts exclude an extra check of the final readout.}\label{fig:flag-cost}
\end{minipage}\par\smallskip

A verified address settles whether a marked item exists. To estimate how many items are marked, the measurements must resolve the angle $\theta$ in Eq.~\rotationnumber{} to the required precision. Quantum counting  proposed by Brassard et al. extracts this angle by a Fourier transform on a control register, then estimates $M=N\sin^2\theta$~\citep{Brassard1998}\label{use:C054}. The counting algorithm  of Aaronson and Rall instead measures ordinary Grover runs at selected lengths. For $M>0$, a relative error of $\epsilon$ at constant confidence costs $O(\epsilon^{-1}\sqrt{N/M})$ queries~\citep{AaronsonRall2020}\label{use:C055}. Distinguishing inputs whose Hamming weights give disjoint allowed estimates yields query lower bounds for approximate counting  as established by Nayak and Wu~\citep{NayakWu1999}\label{use:C056}.

The relation $M=Np$ for a uniform input connects counting with the more general task of estimating an initial success probability. Maximum-likelihood amplitude estimation  of Suzuki et al. fits $p$ to the counts of marked outcomes measured after several different numbers of Grover iterations~\citep{Suzuki2020}\label{use:C099}. Iterative amplitude estimation  of Grinko et al. uses the current confidence interval for $\theta$ to select the next power, then maps the final angle interval to one for $p=\sin^2\theta$~\citep{Grinko2021}\label{use:C100}. In both methods every repetition incurs the query cost of its chosen power.

The preceding measurement rules assume ideal Grover iterations. If a phase oracle independently applies the identity with a fixed probability strictly between zero and one and gives no failure signal  in the model of Regev and Schiff, any bounded-error algorithm needs $\Omega(N)$ oracle calls even to distinguish one marked item from none~\citep{RegevSchiff2008}\label{use:C078}. If each call instead marks the target with a small, independently fluctuating, zero-mean phase error  in the model of Shenvi et al., single-target Grover search without error correction retains $O(\sqrt N)$ scaling only if the root-mean-square phase error is $O(N^{-1/4})$~\citep{ShenviNoise2003}\label{use:C079}.

When noise acts on the register between oracle calls, restarting limits the time spent in a noisy coherent evolution. Fault-ignorant search  of Vrana et al. schedules rounds without knowing the noise rate and checks each measured candidate reliably. For one marked item and sufficiently weak but constant depolarizing noise, this strategy can use fewer queries than noiseless classical search at the same fixed error tolerance, by a constant factor. Its query count still grows linearly with $N$ in this regime~\citep{Vrana2014}\label{use:C080}.

Hardware measurements illustrate why the denominator in a restart cost must match the trials being counted. In a superconducting implementation  reported by Pokharel and Lidar, dynamical decoupling improved four- and five-qubit searches relative to the classical success probability at the same query budget. In a separate two-logical-qubit experiment, the authors discarded outcomes flagged by the error-detecting code~\citep{Pokharel2024}\label{use:C094}. For a restart after each discarded trial, the success probability per attempt is the acceptance probability times the probability of success among accepted trials.

\subsection{Costs beyond queries and restricted access}\label{sec:cost-v}

For a search which ends with a verified answer, the cost of each attempt includes the gates between oracle calls. In a standard single-target search, each diffusion acts on all $\log_2 N$ address qubits, giving $O(\sqrt N\log N)$ elementary gates outside the oracle over the run. Searching smaller groups of addresses can reduce this overhead. For a unique target, a slight increase in queries suffices to bring the other gate count down to $O(\sqrt N\log\log N)$~\citep{GroverTradeoff2002}\label{use:C061}. Recursively amplifying searches on smaller address spaces extends the saving to $O(\sqrt N\log^{(h)}N)$ other gates for $O(\sqrt N)$ queries, where $\log^{(h)}$ denotes $h$ successive logarithms, $h$ is fixed, and $N$ is sufficiently large~\citep{Arunachalam2017}\label{use:C062}.

The depth of a diffusion step also depends on the available gates and workspace. Reflecting about $\ket{0^n}$ requires a phase conditioned on all address bits. One ancilla-free construction implements a general multiply controlled one-qubit gate in $O(n^2)$ elementary gates on an $n$-qubit network  as shown by Barenco et al.~\citep{Barenco1995}\label{use:C069}. Even for a three-qubit Toffoli, minimizing the number of $T$ gates and minimizing the number of sequential $T$ layers lead to different circuits. A four-$T$ implementation uses an ancilla measurement and a conditional Clifford correction~\citep{JonesToffoli2013}\label{use:C070}. An implementation with four ancillas executes all seven $T$ or $T^\dagger$ gates in one parallel layer~\citep{Selinger2013}\label{use:C071}. The former saves $T$ states, while the latter reduces $T$-depth when workspace is available.

A shorter diffusion circuit can change the success probability if it implements a different mixing operation. In a palindromic sequence, selected full-register diffusions are replaced symmetrically by shallower operations  in the design of Zhang et al.~\citep{ZhangDepth2026}\label{use:C076}. The relevant comparison is the expected circuit depth per successful search. The savings from shallower diffusion must cover any extra iterations or retries, whose cost includes the depth of the oracle itself.

Inside a marking oracle, a Boolean predicate can be represented by an XOR--AND inverter graph. CNOT gates form the two input parities of each AND node. The minimum number of ANDs needed to compute $f$ with free XORs and inversions is its multiplicative complexity $c_\land(f)$. For a graph attaining this minimum, the construction  of Meuli et al. gives~\citep{Meuli2019}\label{use:C063}
\begin{equation}
 N_{\mathrm T}\leq4c_\land(f),\qquad n_{\rm anc}=c_\land(f).
 \label{eq:meuli-cost}
\end{equation}
Each product occupies one clean work qubit until its last use. Reusing that qubit earlier can require recomputation.

Computing and then erasing a product allows phase deviations of paired relative-phase Toffoli gates to cancel in suitable circuits~\citep{Maslov2016}\label{use:C072}. Figure~\ref{fig:temporary-and} shows the temporary logical AND  introduced by Gidney underlying the factor of four in Eq.~\eqref{eq:meuli-cost}. Computing the product costs four $T$ gates. Measurement and a conditional controlled-$Z$ clear it without further $T$ gates~\citep{Gidney2018}\label{use:C073}.

\par\smallskip\noindent\begin{minipage}{\columnwidth}\centering
\includegraphics[width=.85\linewidth]{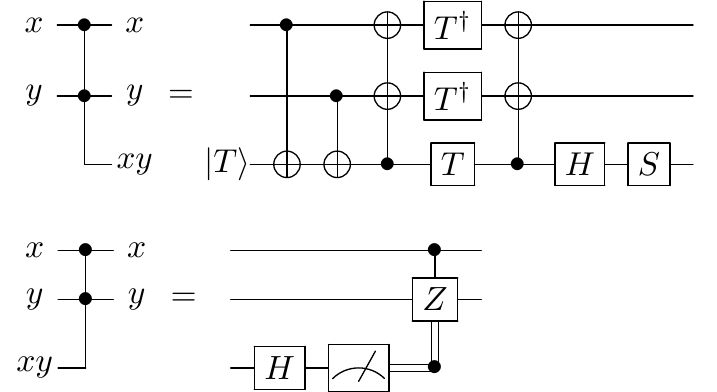}
\captionof{figure}{Temporary logical AND. The upper circuit stores $xy$ at a cost of four $T$ gates, including $\ket{T}$ preparation. The lower circuit clears $xy$ at zero $T$ cost. Reproduced from Fig.~3 of Craig Gidney~\citep{Gidney2018}\label{use:C160} under \href{https://creativecommons.org/licenses/by/4.0/}{CC BY 4.0}.}\label{fig:temporary-and}
\end{minipage}\par\smallskip

An oracle comparing a sum with a threshold may use a ripple-carry adder. As in its classical counterpart, each carry feeds the next bit position. Temporary logical ANDs reduce the $T$-count of this $n$-bit adder from $8n+O(1)$ to $4n+O(1)$~\citep{Gidney2018}. After synthesis, the ordering of gates still matters for depth. Matroid partitioning groups $T$ gates into parallel layers in CNOT+$T$ circuits and extends heuristically to circuits with Hadamards~\citep{Amy2014}\label{use:C074}. Phase teleportation in the ZX-calculus can also combine or cancel phase gates while retaining the other gates~\citep{Kissinger2020}\label{use:C075}.

For example, the cost of verifying an AES key depends on the qubits, gate count, and depth of a reversible encryption circuit  as evaluated by Grassl et al.~\citep{Grassl2016}\label{use:C095}. A bound on circuit depth can favor allocating extra qubits to perform operations in parallel, as in the analysis of AES and LowMC  by Jaques et al.~\citep{Jaques2020}\label{use:C096}. Under a width limit, changing how S-box values are computed and erased can free workspace during an AES evaluation~\citep{Zou2020}\label{use:C097}. The S-box itself also admits circuits with different width and $T$-depth, so a resource estimate must specify which circuit implements it~\citep{HuangSun2022}\label{use:C098}.

When the predicate reads stored data, its resource estimate must also include the lookup. In bucket-brigade quantum memory, a basis address activates a path of logarithmic length in a switching tree serving $N$ cells  as proposed by Giovannetti et al.~\citep{Giovannetti2008}\label{use:C081}. If the data form a fixed classical table, the lookup can instead be compiled into gates. One quantum read-only memory construction uses $4L-4$ $T$ gates for $L$ words~\citep{BabbushEncoding2018}\label{use:C082}. This $T$-count is independent of word length, although writing a longer output still requires more target qubits.

Thus far, each candidate has been assigned the same verification circuit. Suppose instead that checking candidate $x$ takes $\tau_x$ time steps. Padding all checks to $\tau_{\max}$ gives a cost of order $\sqrt N\,\tau_{\max}$ for one marked item. If the individual times are known, the search can group candidates by checking time and amplify them at different stages. The known-time bound  of Ambainis~\citep{AmbainisVariable2010}\label{use:C064} gives the tight bounded-error cost of finding a marked item or reporting an empty marked set,
\begin{equation}
 T_{\rm var}=\Theta\!\left(\sqrt{\sum_x\tau_x^2}\right).
 \label{eq:variable-cost}
\end{equation}
For example, one check of duration $\sqrt N$ and $N-1$ unit-time checks give a sum of squares of $2N-1$. Equation~\eqref{eq:variable-cost} then gives a search time of order $\sqrt N$, while padding all checks takes order $N$. A bound $B\geq\sum_x\tau_x^2$ is useful even when the individual times are unknown. In this setting a predetermined amplification schedule gives $O(\sqrt B\log N)$ time without estimating the success probability at each stage~\citep{AmbainisVariable2023}\label{use:C065}.

Checking times can also vary among branches of a single coherent computation. Variable-time amplitude amplification  developed by Ambainis then accounts for the longest stopping time and the root-mean-square stopping time weighted by the probabilities of halting at the different stages~\citep{AmbainisVTAA2012}\label{use:C077}.

These time bounds assume a particular form of access to the input. If one query can ask a collective yes/no question about multiple items, a single such query suffices in a model with many subsystems and a readout sensitive to small probability biases~\citep{Grover1998b}\label{use:C083}. Access to a circuit description also changes the classical benchmark. For some satisfiability instances, a classical tensor-network simulation exploits structure in the given oracle circuit  as demonstrated by Stoudenmire and Waintal~\citep{Stoudenmire2024}\label{use:C084}. Comparing costs therefore requires specifying what representation of the input each algorithm receives.

The requested output matters even with the usual marking oracle. Suppose the database has $K$ equal blocks and one target. Identifying only its block saves order $\sqrt{N/K}$ queries in the large-block limit  as shown by Grover and Radhakrishnan~\citep{GroverPartial2005}\label{use:C090}. Global iterations move amplitude between blocks, and block-local iterations redistribute it within a block. In the large-block analysis, their counts can be chosen so that the amplitudes in nontarget blocks vanish at readout~\citep{Korepin2005}\label{use:C091}. Recovering the full address would require searching the returned block as well.

A different choice of access model is to supply a target Hamiltonian. Adding the prepared-state projector to the target projector, each with energy scale $E$, drives the initial state to a single target in time $\pi\sqrt N/(2E)$ for initial overlap $1/\sqrt N$ and $\hbar=1$  as derived by Farhi and Gutmann~\citep{Farhi1998}\label{use:C085}. An adiabatic implementation instead interpolates between the initial and target Hamiltonians. Slowing the interpolation near the minimum gap gives $O(\sqrt N)$ evolution time at fixed error tolerance  as established by Roland and Cerf~\citep{Roland2002}\label{use:C086}. Both comparisons require specifying the Hamiltonian strength as well as the evolution time.

Local access adds a cost for moving amplitude. On the Boolean hypercube a discrete walk changes the coin operation at the target vertex and locates it in $O(\sqrt N)$ oracle calls~\citep{Shenvi2003}\label{use:C087}. For a quantum robot confined to a fixed-dimensional grid, both travel and queries count toward the search time. One grid algorithm takes $O(\sqrt N)$ time for $d\geq3$, with a polylogarithmic overhead in two dimensions~\citep{AaronsonAmbainis2005}\label{use:C088}.

Figure~\ref{fig:spatial-walk} shows a search circuit for a two-dimensional square lattice, where a walk step can move amplitude only to neighboring sites. With a single marked site, a controlled walk using an ancilla raises the target probability to a constant in one run  as shown by Tulsi~\citep{Tulsi2008}\label{use:C066}. The earlier walk required an outer round of amplitude amplification to reach constant success. Removing that overhead reduces the total time from $O(\sqrt N\log N)$ to $O(\sqrt{N\log N})$.

\par\smallskip\noindent\begin{minipage}{\columnwidth}\centering
\includegraphics[width=.90\linewidth]{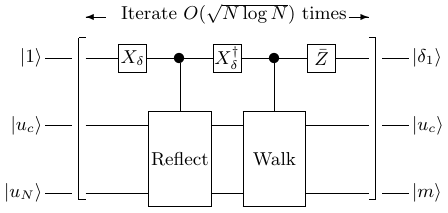}
\captionof{figure}{Local search on a square lattice. The ancilla on the top wire controls the marked-state reflection and the walk on the coin and position registers. The walk advances amplitude through neighboring sites. The bracket gives the number of repetitions for constant target probability. Reprinted with permission from Fig.~1 of A. Tulsi, \href{https://doi.org/10.1103/PhysRevA.78.012310}{\emph{Phys. Rev. A} 78, 012310 (2008)}~\citep{Tulsi2008}\label{use:C161}. Copyright 2008 by the American Physical Society.}\label{fig:spatial-walk}
\end{minipage}\par\smallskip

The walk operator also determines how the lattice dimension enters the cost. For a continuous-time walk on a periodic cubic lattice, search takes order $\sqrt N$ time for $d>4$, with logarithmic overhead at $d=4$~\citep{Childs2004}\label{use:C067}.

A walk can also search a graph of data configurations. In the element-distinctness algorithm, a vertex records a subset of previously queried positions and their values. Updating this subset allows a pair of equal values, when present, to be found in $O(N^{2/3})$ input queries~\citep{Ambainis2007}\label{use:C089}. For a walk derived from a reversible ergodic Markov chain, the bound separates the cost $S$ of preparing a coherent encoding of the stationary distribution, the cost $U$ of one walk update, and the cost $C$ of a conditional phase flip on marked vertices  of Magniez et al.~\citep{Magniez2011}\label{use:C068}. Its bounded-error search cost satisfies
\begin{equation}
 T_{\rm walk}=O\!\left(S+\frac{1}{\sqrt\mu}
                   \left(\frac{U}{\sqrt\Delta}+C\right)\right).
 \label{eq:walk-cost}
\end{equation}
Here $\mu$ lower-bounds the stationary probability of the marked set whenever that set is nonempty, and $\Delta$ is the spectral gap of the chain. The factor $1/\sqrt\Delta$ multiplies the cost of an update, so two walks with the same marked mass and checking cost can have different search costs.

In the applications of Section~\ref{sec:applications}, these distinctions determine what one Grover iteration entails. For example, estimating the cost of a key search starts with the reversible key check, the workspace it requires, and the number of times it must run.

\suppressfloats[t]

\section[Applications of Grover's algorithm in specific problems and practical implementations]{Applications of Grover's algorithm in specific problems and practical implementations}\label{sec:applications}
\subsection{Cryptanalysis}
\subsubsection{Key search on AES}
\begin{figure}[h]
\centering
\includegraphics[width=\linewidth]{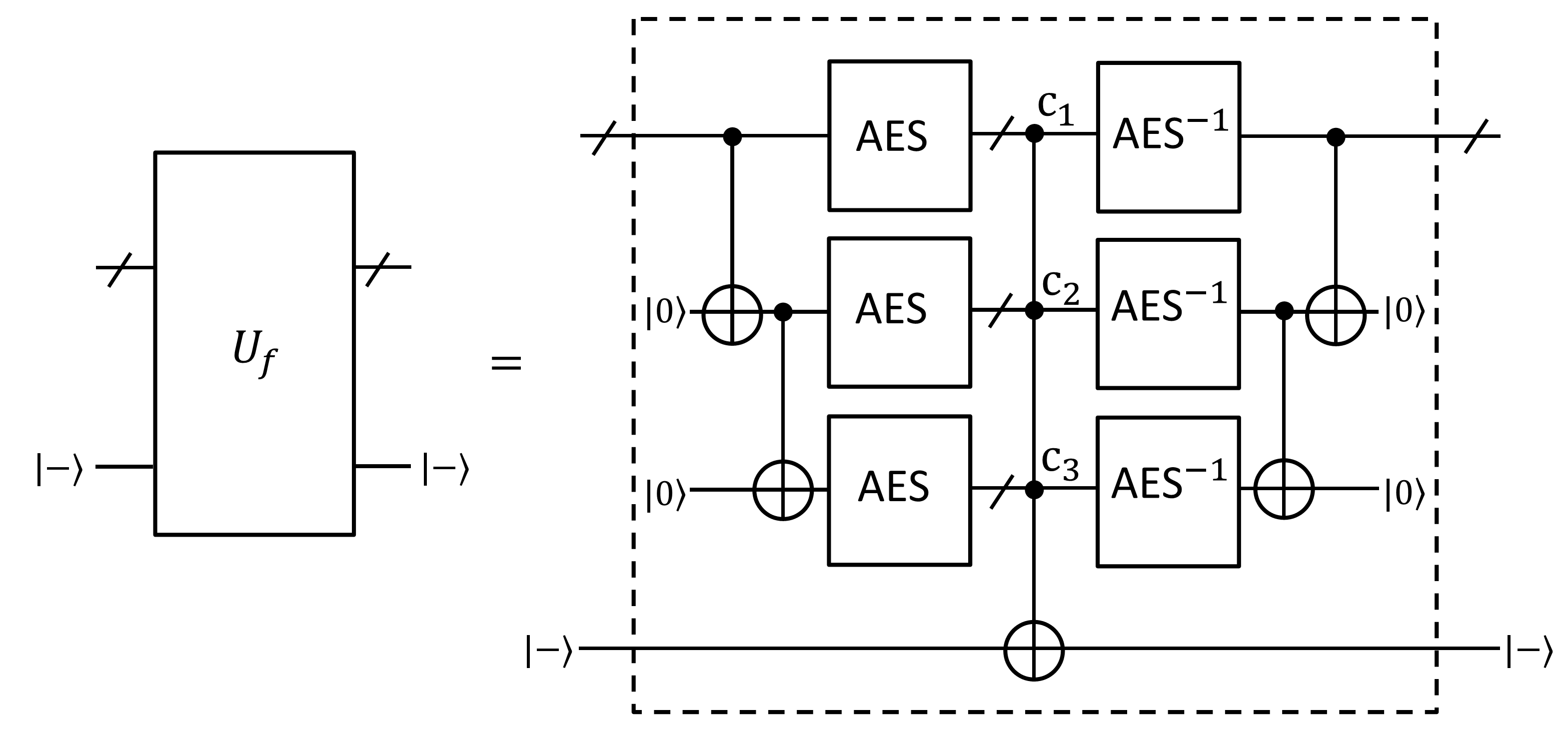}
\caption{Reversible AES-128 key test with three known plaintext--ciphertext pairs. The forward blocks encrypt, the joint test marks a match, and the inverse blocks restore the work registers. Figure~3 of the author manuscript of Grassl et al., \href{https://doi.org/10.1007/978-3-319-29360-8_3}{\emph{Applying Grover's Algorithm to AES: Quantum Resource Estimates}}, LNCS 9606, 29--43 (Springer, 2016)~\citep{Grassl2016}. Licensed by Springer Nature Customer Service Center GmbH. This figure is excluded from the article\textquotesingle s Creative Commons licence.}
\label{figAES1}
\end{figure}

Grover's algorithm offers a quadratic speedup for unstructured search, which translates directly into an accelerated exhaustive key search against symmetric block ciphers, with the widely deployed AES as the canonical target~\citep{BaksiJang2024QuantumAES}. Grassl, Langenberg,  Roetteler, and Steinwandt proposed applying Grover's algorithm to attack AES and estimated the required resources~\citep{Grassl2016}. The oracle in Grover's algorithm is a Boolean predicate $f : \{0,1\}^k \to \{0,1\}$ implemented via a quantum circuit $U_f$ (Fig.~\ref{figAES1}). The key insight is to define $f$ as a key-verification function. For a candidate key $K$, it encrypts a set of fixed plaintexts $m_1,\ldots,m_r$ and compares the results with the known ciphertexts $c_1,\ldots,c_r$ as follows.
\begin{equation}
f(K) := (\mathrm{AES}_K(m_1) = c_1) \wedge \ldots \wedge (\mathrm{AES}_K(m_r) = c_r).
\end{equation}
Then $f(K) = 1$ if and only if $K$ is the secret key, and Grover's algorithm recovers $K$ with about $\lfloor\frac{\pi}{4}\sqrt{2^k} \rfloor$ iterations. Constructing this oracle requires a reversible AES circuit, so the required quantum resources, including qubit count, gate count, and circuit depth, determine the real-world security of AES against a quantum adversary.

\begin{figure}[h]
\centering
\includegraphics[width=.95\linewidth]{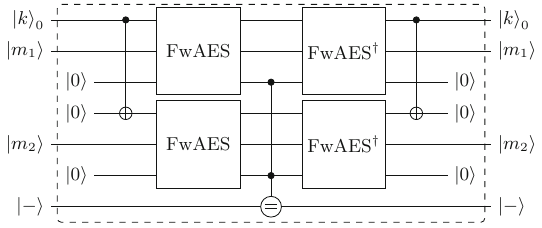}
\caption{AES key test with two plaintext--ciphertext pairs. The equality test compares both encryption results with the known ciphertexts before the adjoint circuits clear them. Figure~4 of Jaques et al., \href{https://doi.org/10.1007/978-3-030-45724-2_10}{\emph{Implementing Grover Oracles for Quantum Key Search on AES and LowMC}}, LNCS 12106, 300 (Springer, 2020)~\citep{Jaques2020}. \textcopyright{} IACR 2020. Licensed by Springer Nature Customer Service Center GmbH. This figure is excluded from the article\textquotesingle s Creative Commons licence.}
\label{figAES2}
\end{figure}

In the study by Jaques et al. under NIST's MAXDEPTH constraint~\citep{Jaques2020}, the authors considered a wider circuit (more qubits) in exchange for a shallower one, illustrating that minimizing oracle depth is crucial to make the most of the available depth budget. Figure~\ref{figAES2} shows the test for $r=2$. To reduce the cost of the reversible AES oracle, the S-box implementation can be translated into Q\# and use depth-one $T$-gate AND constructions in place of equivalent CCNOT operations. The in-place key schedule can also generate only the key words needed in a given round rather than computing unnecessary intermediate words. These choices reduce workspace and circuit depth in the implementation discussed by Jaques et al.

Jang, Baksi, Kim, Song,  Seo, and Chattopadhyay systematically explored Grover key-recovery attacks on AES-128/192/256 by building a pool of 26 implementations per variant (78 total)~\citep{JangAES2025}. Their study presents AES implementations with the lowest Toffoli depth and overall circuit depth and derives the following reported quantum attack complexities of $2^{156.2630}$ for AES-128, $2^{221.5801}$ for AES-192, and $2^{286.0731}$ for AES-256.

\subsubsection{Cryptanalysis of Hash functions}
Beyond exhaustive key search, Grover's algorithm accelerates other cryptanalytic tasks as well, with hash functions being an example. Brassard, H{\o}yer, and Tapp laid the algorithmic foundation for quantum collision search ~\citep{BHTHash1997}. It finds collisions in arbitrary r-to-one functions after only $O(\sqrt[3]{N/r})$ expected evaluations of the function. The collision-finding procedure $\mathrm{Collision}(F,k)$ first selects a subset $K\subseteq X$. It then applies Grover search to identify an element $x_1\in X\setminus K$ with $F(x_1)=F(x_0)$ for some $x_0\in K$. 

\begin{figure}[htb]
\centering
\includegraphics[width=.89\linewidth]{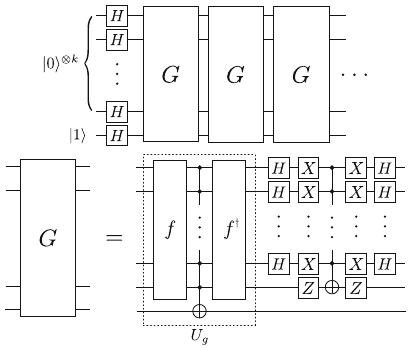}
\caption{Grover search for a preimage of digest $y$. Each iterate uses $U_g$ to compute $f(x)$, test equality with $y$, and uncompute the hash before diffusion. Figure~1 of Amy et al., \href{https://doi.org/10.1007/978-3-319-69453-5_18}{\emph{Estimating the Cost of Generic Quantum Pre-image Attacks on SHA-2 and SHA-3}}, LNCS 10532, 320 (Springer, 2017)~\citep{AmyPreimage2017}. \textcopyright{} Springer International Publishing AG 2017. Licensed by Springer Nature Customer Service Center GmbH. This figure is excluded from the article\textquotesingle s Creative Commons licence.}
\label{figHash2}
\end{figure}

Amy, Di Matteo, Gheorghiu, Mosca, Parent, and Schanck investigated the cost of using Grover's quantum search algorithm in the context of pre-image attacks on hash functions~\cite{AmyPreimage2017}. Let $f : \{0, 1\}^k \to \{0, 1\}^k$ be an efficiently computable function. For a fixed $y \in \{0, 1\}^k$, the value $x$ such that $f(x) = y$ is called a pre-image of $y$. A quantum computer can perform the same search with $2^{k/2}$ queries to $f$ by using Grover's algorithm (Fig.~\ref{figHash2}). For both SHA-256 and SHA3-256, they found that the total cost, including classical processing, was approximately $2^{166}$ basic operations. Parallel quantum search has a strictly larger total cost than sequential search but the time--area trade-off is qualitatively different from the classical case. Although dedicated circuit optimizations may lower these estimates, the implied reduction in effective security bits is likely to remain limited.

\subsection{Structured problems}
Grover's algorithm can be directly applied to unstructured search in a number of iterations of order $\sqrt N$. Many problems have structured solution spaces. In these problems, candidate solutions are built by extending partial assignments which can be tested against a subset of the constraints. Cerf, Grover, and Williams proposed a nested quantum-search method which uses the branching structure of a search tree to reduce the cost of finding a solution~\citep{CerfNested2000}. For the typical hard constraint-satisfaction instances considered in their analysis, the iteration count scales as $N^{\alpha/2}$. The exponent $\alpha<1$ depends on the problem and the nesting scheme, and the quantum method gives a quadratic improvement over the corresponding classical nested search. 

This approach aims to use quantum computers to accelerate the solution of NP-complete problems, providing a faster quantum algorithm for structured search problems than previously known methods. Although the computation time still increases exponentially with the size of the problem, the coefficient has been reduced, depending on the number of nesting layers and the problem itself.

\subsection{Adaptive search}
A different regime arises when the target cannot be specified a priori but must be discovered through successive improvement. Pure adaptive search (PAS) is an idealized stochastic algorithm for unconstrained global optimization. Bulger, Baritompa and Wood presented the framework of Grover adaptive search~\citep{BulgerPAS2003}. Grover's quantum search algorithm provides a way to generate the PAS iterates. It marks the region below the current best value as the target set and finds an improving candidate with probability $g_r(p)$ after $r$ iterations. Here, $r$ is the number of Grover rotations and $p$ is the fraction of marked states.
\begin{equation}
g_r(p)=\sin^2 [(2r+1)\arcsin(\sqrt{p})].
\end{equation}

\begin{figure}[h]
  \centering
  \begin{tikzpicture}
    \begin{axis}[
      width=8cm, height=8cm,
      unit vector ratio=1 1,
      xmin=0, xmax=1,
      ymin=0, ymax=1, 
      xlabel={$p$},
      ylabel={$g_r(p)$},
      grid=major,
      domain=0:1,
      samples=1000
    ]
      \addplot[blue, very thick]
        {sin(7*asin(sqrt(x)))*sin(7*asin(sqrt(x)))};
    \end{axis}
  \end{tikzpicture}
  \caption{Success probability $g_3(p)$ after three Grover iterations versus the initial marked fraction $p$. The curve is calculated from $g_3(p)=\sin^2(7\arcsin\sqrt p)$. The intervening minima show why a fixed run length can miss an improving candidate even when the marked fraction increases.}
\label{grp}
\end{figure}
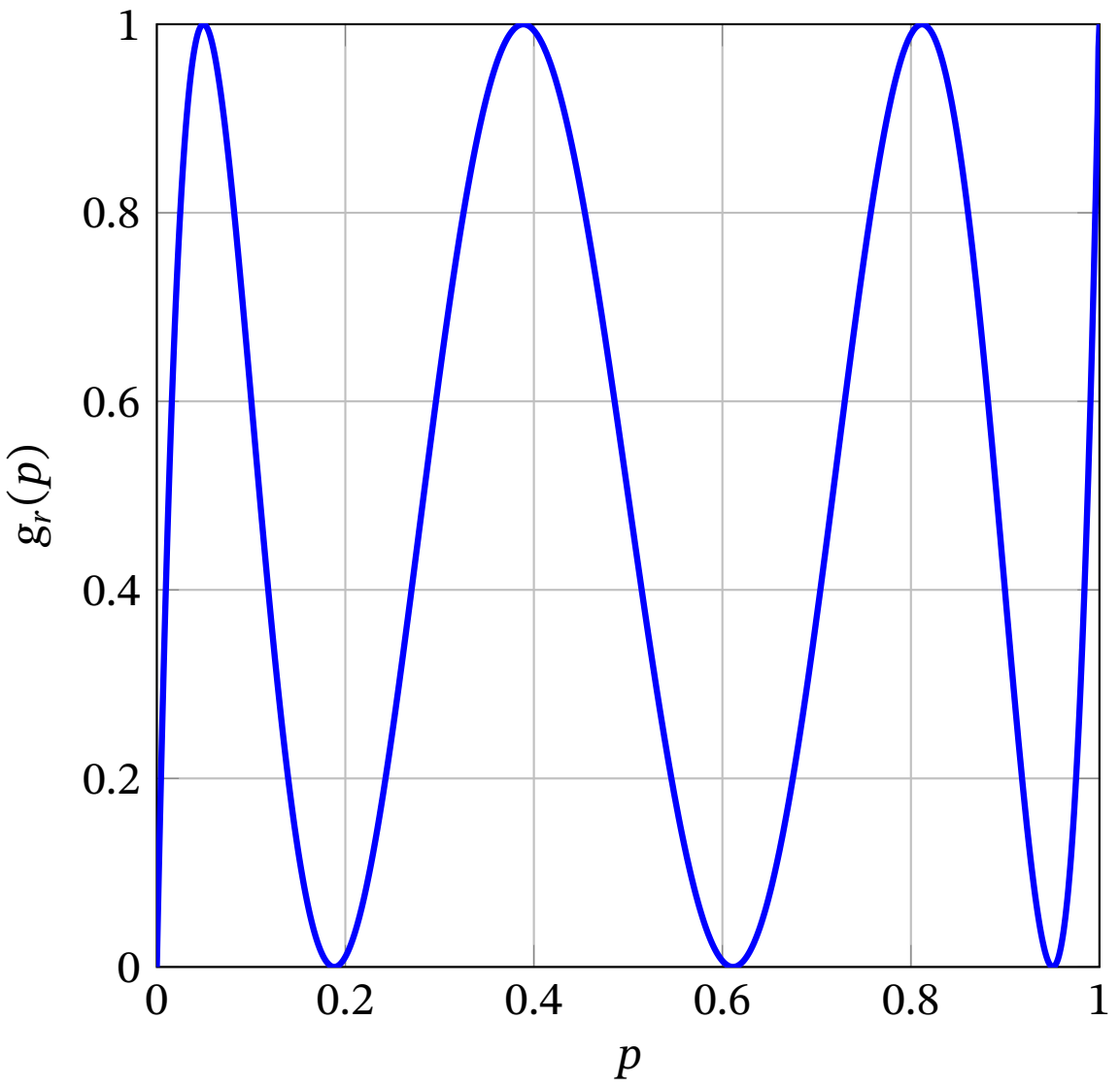

A fixed $r$ works well only when the distribution of function values makes $g_r(p)$ close to one. This can give high success probability on average, but it is not robust, motivating variable rotation counts in subsequent work (Fig.~\ref{grp}). Baritompa, Bulger and Wood proposed an improved method~\citep{Baritompa2005}. It proposes a precomputed rotation-count schedule for Grover Adaptive Search. It generates a fixed sequence $r_1$, $r_2$, \ldots{}  before seeing the optimization problem. The method iteratively maintains $u$ (the cumulative distribution function of the improving fraction) and $E_u=1-\int_0^1u(y)\,dy$ (its expectation). For each candidate $r$, it computes the updated distribution $v$ after $r$ rotations and its expectation $v(y)=u(y)+y\int_y^1\frac{g_r(t)}{t}\,du(t)$ and $E_v=1-\int_0^1 v(y)\,dy$. The benefit is $(E_u - E_v)$ (the expected decrease in the improving fraction), and the cost is $r+1$. The method chooses the $r$ which maximizes the benefit-to-cost ratio $b = \frac{E_u - E_v}{r+1}$. This greedy procedure aims to perform Grover adaptive search with the lowest estimated cost by selecting the rotation count at each step.

\subsection{Application of quantum amplitude amplification and amplitude estimation}
The quantum amplitude amplification mechanism underlying Grover's algorithm applies the operator Q repeatedly to rotate the amplitude of the target state by $2\theta$ per step. Amplitude estimation can then be used to determine the rotation frequency~\citep{Brassard2002}. It improves the estimation accuracy from the classical Monte Carlo scaling of $O(1/\sqrt{N})$ to $O(1/N)$, achieving a quadratic speedup. Since the pioneering work of Abrams and Williams, this principle has been shown to be broadly applicable. Quantum algorithms can obtain an exponential speedup over the fastest known classical deterministic algorithms and a quadratic speedup over classical Monte Carlo methods when computing numerical integrals and descriptive statistics of stochastic processes~\citep{Abrams1999}. Montanaro further generalized this framework to any randomized or quantum subroutine with bounded variance, achieving a near-quadratic speedup in estimating expected values; when combined with quantum walks under a Chebyshev cooling schedule, the resulting algorithm quadratically accelerates the partition-function estimation of the Ising model, graph colourings, and matchings over the fastest known classical algorithms~\citep{Montanaro2015}. In finance, Woerner and Egger brought amplitude estimation to practical risk management by constructing indicator functions and conditional operators for efficient Value-at-Risk and Conditional Value-at-Risk estimation, and demonstrated the algorithm on real IBM Q hardware for Treasury-bill pricing, confirming that the quantum approach outperforms Monte Carlo in convergence once $N \ge 16$ samples are used~\citep{Woerner2019}. Quantum amplitude amplification and estimation further expand the applications of Grover's algorithm, endowing it with higher potential value.

To meet the practical constraints of near-term NISQ devices, Suzuki et al. proposed the maximum-likelihood amplitude estimation (MLAE) algorithm, which replaces quantum phase estimation with classical maximum-likelihood post-processing, reducing the required number of CNOT gates by roughly 7--18 times and the qubit count to 3~\citep{Suzuki2020}. Grinko et al. introduced Iterative QAE (IQAE), which relies solely on Grover iterations while providing rigorous convergence proofs and error bounds, empirically outperforming the other QPE-free amplitude-estimation methods~\citep{Grinko2021}. Uno et al. further modified the structure of the Grover operator so that a product state becomes the optimal input, proving that under depolarizing noise the proposed method approaches the ultimate accuracy characterized by the quantum Fisher information, thereby substantially enhancing robustness against noise~\citep{Uno2021}. These works support the practical implementation of quantum amplitude amplification and estimation in engineering applications.
\nocite{Wu2019}
\begin{figure*}[!htbp]
\centering
\begin{minipage}[c]{.48\textwidth}\centering
\includegraphics[width=.90\linewidth]{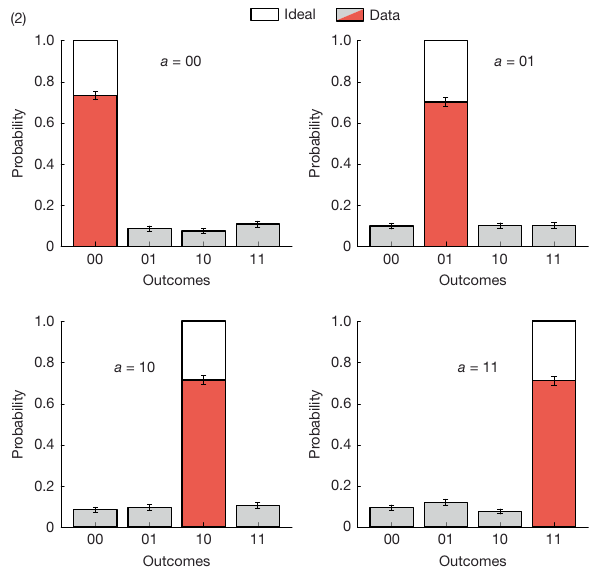}
\end{minipage}\hfill
\begin{minipage}[c]{.48\textwidth}\centering
\includegraphics[width=.92\linewidth]{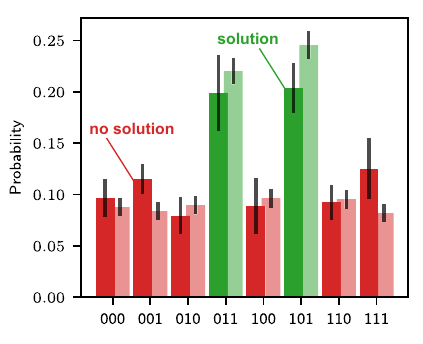}
\end{minipage}
\caption{Output probabilities after one Grover iteration. On the left, each panel marks a different address $a$. Bars show measurements and outlines give ideal probabilities. On the right, green denotes the two marked addresses. Dark bars show measurements and light bars show simulations. Cropped from Main et al., Fig.~3c(2)~\citep{Main2025} (\textcopyright{} the authors 2025), and Butt et al., Fig.~3b~\citep{Butt2026} (\textcopyright{} the authors 2026), under \href{https://creativecommons.org/licenses/by/4.0/}{CC BY 4.0}.}\label{fig:experimental-search}
\end{figure*}

\subsection{Experimental demonstrations of Grover search}\label{sec:experimental-search}

Small search spaces allow the success probability in Eq.~\eqref{eq:grover} to be read directly from the measured output distribution. On a diamond nitrogen-vacancy processor, Wu et al. selected each of four addresses in turn and measured the final spin populations for each oracle setting~\citep{Wu2019}. Figure~\ref{fig:experimental-search} compares two trapped-ion implementations with the same initial marked fraction, $M/N=1/4$. For uniform preparation, $\theta=\arcsin\sqrt{M/N}=\pi/6$, so one ideal Grover iteration gives $P_1=\sin^2(3\theta)=1$ in both experiments.

Main et al. distributed a two-qubit search register across two ion-trap modules connected by an optical link. One teleported gate marked the target and a second implemented diffusion. For each marked address $a$, the height of the corresponding measured bar in Fig.~\ref{fig:experimental-search} (left) estimates the probability of returning $a$. Averaging over the four oracle settings, with 500 runs per setting, gave a success probability of $71(1)\%$~\citep{Main2025}.

Butt et al. encoded three logical qubits in an $[[8,3,2]]$ code and marked two of the eight addresses in a single oracle setting. Either marked outcome counts as a success. Adding the two measured probabilities in Fig.~\ref{fig:experimental-search} (right) gives $P(011)+P(101)=0.40(4)$~\citep{Butt2026}. The two experiments therefore calculate success probabilities differently from their histograms. The distributed search averages over four single-target settings, whereas the encoded search sums two marked outcomes from the same circuit. Both quantify success for one iteration at a fixed problem size.

\section{Conclusions and outlook}\label{sec:outlook}
Grover's two reflections transfer amplitude to a marked subspace through interference. BBHT quantified that transfer as $P_t^{\mathrm G}=\sin^2((2t+1)\theta)$, fixing both the first success peak and the probability of each independent retry. The best stopping time depends on what the next operation needs. When the output remains coherent, the relevant quantity is the residual unmarked amplitude at the chosen endpoint. Exact amplification removes it for a calibrated overlap; a fixed-point sequence bounds it over an interval. When the next operation checks a classical candidate, failure costs another attempt. The expected work then depends as much on the cost of resetting and checking the circuit as on its peak success probability.

A hardware experiment could hold the predicate and input family fixed, sweep the number of iterations, and record both marked outcomes and elapsed time per attempt. This would allow the peak of the measured success curve and the minimum time per verified answer to be located independently. On a modular processor the timing should include heralding delays; on an encoded processor it should include rejected trials when selection is used. Repeating the sweep at several sizes would separate a change in optimal stopping time from a change in scaling.

An application study can compile the complete reversible predicate and identify the strongest classical procedure available for the same input. Only then can savings in the number of calls be weighed against the work inside each call. Grover's query bound settles how quickly an ideal oracle can concentrate amplitude. Whether that concentration yields a less expensive verified answer remains a property of the predicate, the machine, and the required output together.


\bmsubsection*{Acknowledgments}
We thank Prof. Q. Ai for valuable discussions.
This work was supported by Quantum Science and Technology National Science and Technology Major Project (2023ZD0300200), the National Natural Science Foundation of
China under Grant No.~62461160263, and Guangdong Provincial Quantum Science Strategic Initiative under Grant No.~GDZX2505004.

\bmsubsection*{Supplementary Material}
The accompanying Supporting Information contains Fig.~S1, which shows one Grover rotation, and Fig.~S2, which compares the calculated responses of exact and fixed-point phase schedules.

\bibliography{references.bib}
\end{document}